\documentclass[%
 reprint,
 amsmath,amssymb,
 aps,
]{revtex4-2}

\usepackage{graphicx}
\usepackage{dcolumn}
\usepackage{bm}
\usepackage{amsthm}
\usepackage{amsmath}
\usepackage{amsfonts}
\usepackage{import}
\usepackage{xcolor}
\usepackage{subcaption}
\usepackage[T1]{fontenc}
\usepackage{subcaption}
\usepackage{float}

\newtheorem{theorem}{Theorem}

\begin{document}

\preprint{APS/123-QED}

\title{Phase transitions in stochastic evolutionary games with heterogeneous players \\ and quenched disorder}
\author{Wojciech Misiak}
\affiliation{University of Warsaw, Doctoral School of Exact and Natural Sciences, Faculty of Mathematics, Informatics and Mechanics}%
\author{Jacek Miękisz}%
\affiliation{%
University of Warsaw, Institute of Applied Mathematics and Mechanics
}%

\date{\today}

\begin{abstract}
We introduce stochastic evolutionary games with heterogeneous players on the square lattice with a quenched disorder. They are modifications of the Random-Field Ising Model. The stochastic processes describing the evolution of a population of players in our models do not satisfy the detailed balance conditions. 
We perform stochastic simulations which support a conjecture about the existence of two stationary states in the thermodynamic limit. In particular, we show that the expected relaxation time grows exponentially with the size of the system. We present heuristic arguments for the existence of a phase transition.
\end{abstract}


\maketitle


\section{\label{sec:intro}Introduction}

The existence of phase transitions in two-dimensional lattice  models with a quenched randomness of interactions is one of the fundamental problems in statistical physics. In particular, the Imry-Ma argument suggested the absence of multiple Gibbs states in two-dimensional Random-Field Ising Model \cite{ImryMa}. This was eventually proved by Aizenman and Wehr \cite{AW1,AW2} by showing a general rounding phenomenon. It was suggested in \cite{quenchednoneq} that the same type phenomena are present in non-equilibrium systems. The authors showed that a site disorder destroys the discontinuous phase transition in the two-dimensional reaction-diffusion contact process with absorbing states. On the other hand, we still do not know if there exists a phase transition in the nearest-neighbor Edwards-Anderson model of spin glasses with quenched Bernoulli symmetric interactions \cite{EA}. 

Here we introduce stochastic dynamics of evolutionary games with heterogeneous players located on vertices of the square lattice.   Types are assigned randomly to players and they do not change during the evolution. Payoff matrices are type-dependent. Moreover, every player gets an additional positive payoff if its strategy is aligned with its type. The population evolves by the best-reply dynamics perturbed by the Boltzmann type of noise. For payoff matrices equal to identity, our system is exactly the Random-Field Ising Model. Otherwise, for choices of parameters discussed in our paper, stochastic processes do not satisfy the detailed balance conditions. For a small frequency of minority types, our main model can be seen as a small perturbation of the ferromagnetic Ising model. In this context, the main question we address here is as follows: is it possible that a small random perturbation breaking detailed balance of the physical model with multiple Gibbs states, may not destroy a phase transition? Crawford and De Roeck showed the stability of the uniqueness regime for the ferromagnetic Glauber dynamics under non-reversible perturbations \cite{wojtekDR}. Usuki proved stability of low-temperature coexistence under suitable spin-flip-symmetric perturbations of an equilibrium interaction \cite{usuki}. We cannot apply his result here, it would require an appropriate description of stationary states. It is worth mentioning in this context an expansion around detailed balance presented by Colangeli, Maes, and Wynants \cite{maes}. 

Some results concerning phase transitions in low-dimensional systems with quenched disorder and without detailed balance were obtained in 
\cite{quenchedweron}, in \cite{nonreciprIsing1,nonreciprIsing2} phase transitions were discussed in nonreciprocal Ising models.

Here we perform stochastic simulations in evolutionary game models with quenched disorder. The finite-volume Markov chain which describes population dynamics has the unique bimodal stationary state. We show that the relaxation time of moving between modes grows exponentially with the size of the system which suggests the coexistence of two stationary states in the thermodynamic limit.
 
Our motivation was also to extend evolutionary games on graphs to asymmetric games with some kind of disorder. Games on graphs were introduced by Nowak and May \cite{NowakMay}. They studied the coexistence of cooperation and defection in the Prisoner's Dilemma game with local interactions. Analogies between evolution and stationary states of interacting spins and players were first pointed out by Blume \cite{Blume}.

Similarities and differences between ground-state configurations in classical lattice-gas models of equilibrium statistical mechanics and Nash configurations in evolutionary games on graphs are discussed by Mi\c{e}kisz in \cite{miekiszjpha,miekiszcime}. All models studied so far concerned symmetric games and players could be distinguished only by strategies they played. In our models, players can be one of two types and moreover this assignment is random and fixed. We study stationary behavior of finite populations in such new, more realistic set-up. In particular, we are interested in possibility of abrupt changes of stationary behavior of finite populations. Recently such phase transitions were studied in Prisoner's Dilemma game on Barabási-Albert networks \cite{biophysmath,costpre}.

\section{\label{sec:model}Stochastic dynamics of heterogeneous populations}

We begin by describing configurations of players. They occupy vertices of a finite domain of the square lattice $Z^{2}$, namely the square $\Lambda_{L}$ with the side length $L$ and periodic boundary conditions. Players have at their disposal one of two strategies, $+1,-1$, with $s_{i}$ denoting the strategy of the $i$-th player, $i \in\Lambda_{L} $. The space of configurations is therefore $\Omega_{L} = \{+1,-1\}^{\Lambda_{L}}$. Players are assigned randomly and independently types which are fixed during the dynamics, $t_i\in\{+1,-1\}$ is a type of the $i$-th player, with the probability of type $-1$ denoted by $p$. Such heterogeneous populations have not been discussed before in evolutionary games, see however \cite{ross1}. Players interact with their neighbors. As in standard asymmetric games, payoff matrices are type-dependent,
\begin{align}
    r_{t_i}=\begin{pmatrix}
        a_{t_i}&& b_{t_i}\\
        c_{t_i}&& d_{t_i}
    \end{pmatrix},
\end{align}
where for example $a_{t_i}$ is a payoff of the row player of the type $t_i$ playing $+1$, when the column player plays $+1$. Payoff of a player in games on graphs is the sum of payoffs from games with neighbors, four in our case. Additional payoff results from the alignment of strategies and types of individual players. 

For $s=(s_i, s_{-i}) \in \Omega_{L}$ and $i \in \Lambda_{L}$, the payoff of the $i$-th player is given by 

\begin{equation}\label{payoff}
R(s_i, s_{-i})=ht_is_i+\sum (r_{t_i})_{s_is_j},
\end{equation}
where the sum is with respect to neighbors of $i$ denoted by $-i$. Let us observe that if two payoff matrices are identity matrices and $p=1/2$, then our model, after standard payoff rescaling that is adding constant payoffs to columns of matrices and then multiplying by -1 (in physics we minimize energy, in game theory we maximize payoffs), becomes the Random-Field Ising Model. 

We can incorporate alignment payoffs into payoff matrices and after rescaling we arrive at the model with diagonal payoff matrices and no external field, i.e., $b_{t_i} = c_{t_i}=0$. Here, we focus on the case $r_{t_i}=t_iI$ where $I$ is the identity matrix. We can then call $+1$ players coordinators (or \textit{majority sites}) and $-1$ players anticoordinators (or \textit{minority sites}). 

Now we construct a stochastic evolution of our model. It will be given by a Markov chain on the set of states $\Omega_{L}$. In any discrete moment of time, a player is chosen randomly and it adopts a best-reply strategy to its neighbors, perturbed by noise given by the Boltzmann distribution. Formally we have the following transition probabilities,

\begin{align}\label{mc}
\mathbb P(s^{t+1}|s^t)=\frac1N \frac{\exp(\beta R(s_{i}^{t+1},s_{-i}^{t}))}{\exp(\beta R(s_{i}^{t+1},s_{-i}^{t}))+\exp(\beta R(s_{i}^{t},s_{-i}^{t}))},
\end{align}

where $s^{t+1}$ differs from $s^{t}$ at only a single site $i\in \Lambda_L$ with $s_{i}^t \neq s_{i}^{t+1}$ and $N=L^2$ is the number of players.

Our Markov chain is ergodic, that is it is irreducible, any state can be reached from any other state in a finite number of steps, and aperiodic hence it has a unique stationary state - a probability distribution on its states. It is easy to see that in the limit $\beta \rightarrow \infty$, transition probabilities converge to the deterministic best-reply rule. 

In the following we will consider above matrices (with variations of one parameter) for which we expect two stationary states for the above dynamics in the thermodynamic limit in the case of a small frequency of anticooperators, $p$. For small $p$, our model can be seen as a small perturbation of the ferromagnetic Ising model which results in violating the detailed balance conditions. In fact, we can show that our stochastic process satisfies the detailed balance conditions if and only if traces of two payoff matrices are equal (see Appendix~\ref{app:nodb}).

For small $p$, minority anticooperator types $-1$ are sparse. Imagine for a moment that there is some large minimal distance between them. Then the stochastic dynamics of our model consists of usual Boltzmann updating in the sea of majority sites which favors the existence of two stationary states and non-detailed balance update in the nearest neighborhood of minority sites. 

In the following section, we present results of stochastic Monte-Carlo simulations which support our hypothesis of a phase transition in the thermodynamic limit. In particular, we look at 
frequency $x$ at which the majority sites choose strategy $+1$ as a function of $d_{+1}$. Hence $m=2x-1$ is a magnetization of majority sites. 
\addtocounter{figure}{1}
\begin{figure*}[tbp]
    \includegraphics[width=2\columnwidth]{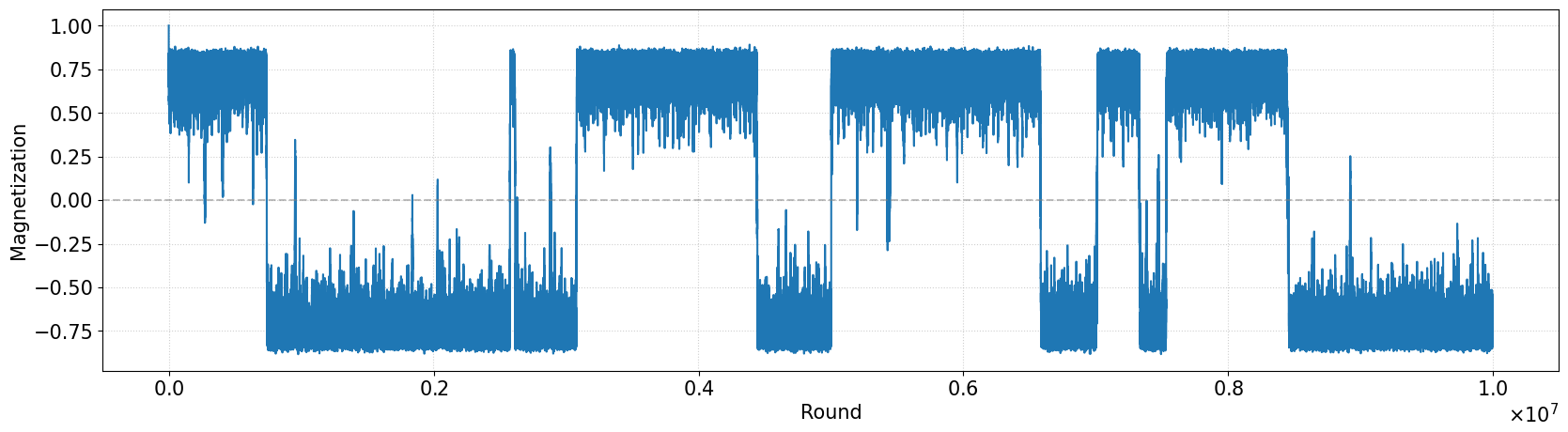}
    \caption{A sample trajectory of the magnetization of majority sites $m=2x-1$ for $L=64$, $\beta=3.84$, $a_{+1}=d_{+1}=1, a_{-1}=d_{-1}=-1$}
    \label{fig:L64beta048jumps}
\end{figure*}
\addtocounter{figure}{-2}
\begin{figure}[H]
    \centering
    \includegraphics[width=1\linewidth]{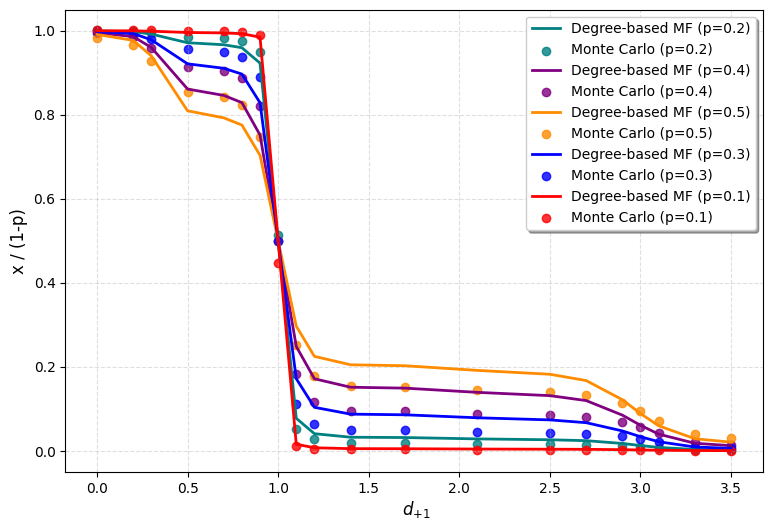}
    \caption{$x/(1-p)$ in the stationary state for various values of $p$ as a function of $d_{+1}$ for $a_{+1}=1, a_{-1}=d_{-1}=-1, \beta=8$. Dots show results of Monte-Carlo simulations and the lines show results of the degree-based mean-field approximation.}
    \label{fig:soft_transition}
\end{figure}
\addtocounter{figure}{1}

\section{\label{sec:simulations}Stochastic simulations}
We begin by randomly assigning types to players, $p$ is the probability of $-1$ minority sites (anticoordinators). Then, each player is assigned the strategy $+1$. At each discrete time a random player is chosen to update its strategy according to the rule (3). 
The time is measured in rounds, each having $N=L^2$ individual updates.

To estimate the statistics of stationary measures, such as the mean magnetization, we initialize the system at $s_i\equiv +1$, simulate the dynamics for a burn-in time $t_{burn}$--- during which the trajectory is discarded allowing the system to equilibrate --- and collect samples during the subsequent sample time $t_{sample}$. Finally, we repeat this for $n_{attempts}$ independent type assignments and present the average in the results.

Figure~\ref{fig:soft_transition} shows the normalized frequency $x/(1-p)$ at which the majority sites choose strategy $+1$ in the stationary state as a function of $d_{+1}$. 
The simulation results were obtained for $L=100, t_{burn}=2\cdot 10^4, t_{sample}=3\cdot 10^4, n_{attempts}=10$. 
We also present results obtained with the degree-based mean-field approximation. These are stationary points of system of ordinary differential equations given in Appendix~\ref{app:mf}. 

For all values of $p$ presented, the frequency changes sharply at $d_{+1}=1$.
The approximate results fit well Monte-Carlo simulations and capture abrupt frequency changes. This suggests a phase transition at $d_{+1} = 1$.

Figure~\ref{fig:L64beta048jumps} shows a sample trajectory of the magnetization $2x-1$ for $p=0.02$, $\beta=3.84$, $a_{+1}=d_{+1} =1, a_{-1}=d_{-1}=-1$, from now on we will use such payoff parameters. We see that the system switches between two modes corresponding to up and down magnetization.

\begin{figure}[h]
    \centering
    \includegraphics[width=\linewidth]{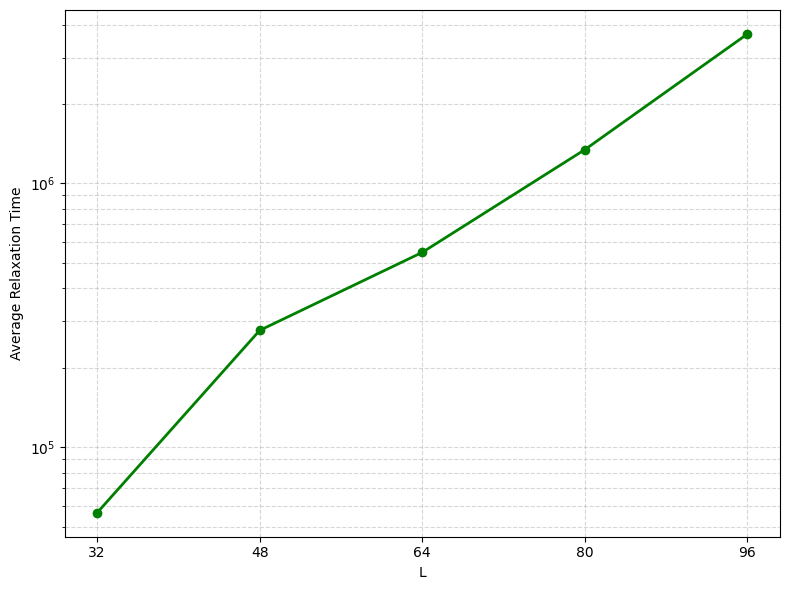}
    \caption{Relaxation time as a function of $L$ for $p=0.02$ and $\beta=3.84$, $a_{+1}=d_{+1} =1, a_{-1}=d_{-1}=-1$}
    \label{fig:finite_scaling}
\end{figure}

To support further our hypothesis of the existence of two stationary states in the infinite-volume limit (the thermodynamic limit) we investigated how the relaxation time of the system to move from the mode of up magnetization to the zero magnetization grows with the size of the system. Figure~\ref{fig:finite_scaling} shows the relaxation time, defined by the number of rounds taken to reach a configuration with $x=(1-p)/2$, starting from the state $s_i\equiv+1$, as a function of $L$, on a logarithmic scale.
For $L=32,48$ the shown times are averages of 200 samples each and for $64,80,96$, of 100 samples. We see that the relaxation time increases exponentially with the size of the system. This is again analogous to the standard Ising model. This suggests that, despite quenched disorder, our two-dimensional evolutionary game model exhibits a first-order phase transition with two coexisting stationary states.

\begin{figure}[h]
    \centering
    \includegraphics[width=1\linewidth]{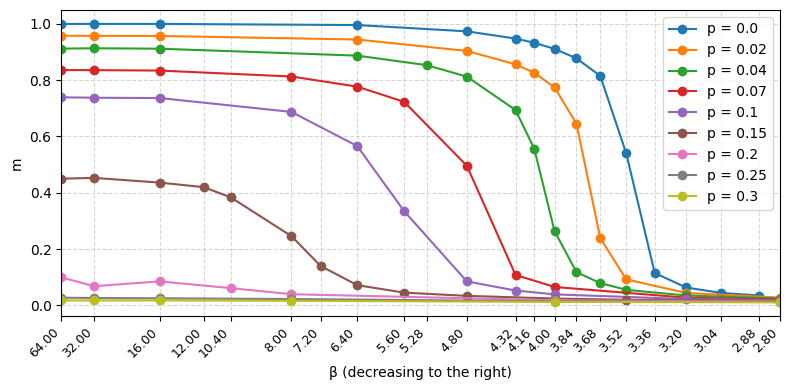}
    \caption{Magnetization $m=2x-1$ in the stationary state for various values of $p$ as a function of $\beta$ for $L=100$, $a_{+1}=d_{+1} =1, a_{-1}=d_{-1}=-1$}
    \label{fig:magnetisation2}
\end{figure}

\begin{figure}[h]
    \centering
    \includegraphics[width=1\linewidth]{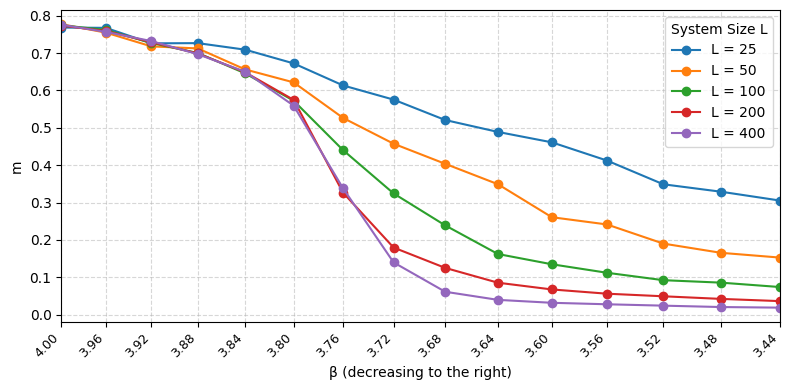}
    \caption{Magnetization $m=2x-1$ in the stationary state for various values of $L$ as a function of $\beta$ for $p=0.02$, $a_{+1}=d_{+1} =1, a_{-1}=d_{-1}=-1$.}
    \label{fig:magnetisation}
\end{figure}

We also investigated dependence of magnetization on the noise level $1/\beta$ which corresponds to the temperature in the Ising model.
Each value presented in Figures~\ref{fig:magnetisation2},~\ref{fig:magnetisation} was obtained with Monte-Carlo simulations for $t_{burn}=2\cdot 10^5, t_{sample}=3\cdot 10^5, n_{attempts}=30$.

Figure~\ref{fig:magnetisation2} presents $m=2x-1$, magnetization in the stationary state for various values of $p\in [0.0, 0.3]$. As $p$ increases, the value of $\beta$ for which the transition occurs also increases. This suggests that the critical $\beta_c$ for which two phases may coexist depends on the proportion of minority sites, $\beta_c=\beta_c(p).$ Magnetization decreases as $p$ grows. For high enough values of $p>p_c \approx0.25$, it is close to zero in a finite system, suggesting that it is $0$ in the infinite system and therefore the stationary measure is unique. This is discussed in the next section. 

Figure~\ref{fig:magnetisation} shows the dependence of $m=2x-1$ in the stationary state on $L$. As the system size $L$ increases, transition becomes sharper, suggesting a second order phase transition similar to one in the Ising model.

\section{Theoretical heuristics}
Various theoretical ideas, while only heuristic, further suggest that the coexistence of phases persists despite the introduction of disorder.

First, we consider the dynamics of a flat interface of a large region of $-1$ sites, surrounded by $-1$ sites. When it approaches a minority site, it uses it to nucleate a new layer, growing at no energy cost. However, upon establishing the layer, the same mechanism works in the opposite direction, eroding the region. Hence, adding impurities does not alter the total average growth rate as its effects are symmetric.
Furthermore, while nucleating a layer, the minority site changes its spin, making the other side of the layer costlier to form and the layer does not extend uniformly. The out-of-phase droplets admit irregular shapes, adhering to the boundaries set by the quenched disorder.

This is also visible when trying to analyze the cumulative payoff of the majority, treating it as a kind of energy. Consider a large region $A$ of $+1$ spins within the $-1$ sea. The minority impurities within $A$ have state $-1$. The surface tension of the region favors $-1$, with only the impurities on the boundary favoring $+1$. To have negative energy and so stability, $A$ needs the internal field from the minority sites and majority site part of the boundary to be compensated by the boundary minority sites. This implies that the boundary $\partial A$ would need to be large compared to the area of $A$ or that $A$ avoids internal minority sites with its shape, along with an abnormally large proportion of impurities on the boundary, weaving it to fit the quenched disorder. Such conditions are easier to achieve for smaller regions, as these can adhere to contours while maintaining regular shapes and avoid internal minority sites. We will refer to such regions as \textit{droplets} and to their boundaries as to \textit{contours}.
The entire domain can be divided into many such droplets, interacting with one another weakly and switching phases somewhat independently, leading to no global order. Whether this is the case seems to depend on the value of $p$, as contours seem too sparse to interact with one another for very low values.

The energetic viewpoint introduces another link, helping explain the growth of $\beta_c(p)$. It suggests that a higher share of impurities strengthens entropy by introducing cheap nucleation seeds and guaranteeing no stationary states even at $\beta=\infty$. To obtain macroscopic order, the system requires lower temperatures to favor energy over entropy.

Now we will discuss dependence of the system's behavior on $p$, the frequency of minority sites. It is clear that at $p=0$, the system is the ferromagnetic Ising model, at $p=1$ it is the antiferromagnetic one, in both cases we have two stationary measures
We also expect this or very small (and by symmetry for very large  $p$. The separated minority impurities serve as cheap nucleation sites, alone insufficient to disturb order. More complex structures are rare, as shown in Appendix~\ref{app:low_p}. As $p$ increases, out-of-phase regions become more common but are still somewhat sparse. Such isolated droplets are then correlated weakly to the global phase but are not common enough to interact meaningfully with one another. It could be that the interaction between adjacent majority site droplets separated by high minority density boundaries interact in a manner resembling the Edwards–Anderson model, with the value of $J_{ij}$ depending on the fraction of minority sites in the boundary. We did not investigate this regime more closely.

As $p$ increases, the regions with high minority share in the boundary become more common, essentially tiling the entire space in metastable droplets interacting with one another.
With further increase, the tiles become smaller, eventually yielding a matrix of regions with no stationary configurations, i.e., such that choosing the best replies leads to fluctuating behavior, even for $\beta=\infty$. This resembles the 2-player game \textit{matching pennies}, in which one player tries to copy the other, who in turn tries not to copy the first, leading to periodic behavior in the best reply dynamics. Such states are also possible for low values of $p$, but then such problematic regions seem rare and localized rather than dictating global behavior. In principle, it can be that this no stationary state property is long range, ruining global order even for small $p$, in a manner similar to the bootstrap percolation~\cite{vanenterbootstrap}, though behavior seems unlikely as the percolating nucleus then begins acting against the nucleated object due to minority sites' dynamical nature. 

\section{Discussion}
\label{sec:Discussion}
We introduced heterogeneous players to a simple evolutionary game on the square lattice. Our model generalizes 
the Random-Field Ising Model. On the other hand, for a small frequency of minority players, it can be also seen as a small perturbation of the ferromagnetic Ising model by interactions that do not satisfy detailed-balance conditions. Therefore one cannot use Imry-Ma argument\cite{ImryMa} and rounding phenomena due to Aizenman and Wehr \cite{AW1}. On the other hand, we may hope that  small perturbations do not destroy phase transition.

We argue that despite quenched disorder, our two dimensional system of interacting players may exhibit a first-order phase transition,  for specific payoff parameters we may have two stationary states in the thermodynamic limit.

To locate a critical point we perform stochastic simulations. They show an abrupt change of the magnetization of majority players with respect to a certain payoff parameter. At the critical point the system switches over time its state between two modes of the unique stationary state of the finite system. We also show that the relaxation time grows exponentially with respect to the size of the system. We also present some heuristic explanations.

However, a rigorous proof remains an open problem. Treatment of the non-monotonic behavior of the impurities seems to be the main challenge here, requiring adjustment of methods.

The global order seems to disappear as the proportion $p$ of minority players increases. Describing the model's behavior near the critical density provided it exists is another open problem.

\section{Acknowledgements}
WM would like to thank the University of Warsaw 'Excellence Initiative –-- Research University' (IDUB) Microgrant for PhD students Programme. JM thanks University of Warsaw IDUB Microgrant Programme. We would like to thank Aernout van Enter for pointing to us relevant results in the Random-Field Ising Model.

This research was carried out with the support of the Interdisciplinary Centre for Mathematical and Computational Modelling University of Warsaw (ICM UW) under computational allocation no G107-2983.

\appendix
\section{Lack of detailed balance}
\label{app:nodb}

\noindent {\bf Definition.} A Markov chain with a state space $S$, a unique stationary measure $\pi$, and a transition matrix $P$, satisfies the \textit{detailed-balance} condition iff
\begin{align}
    \pi_i P_{ij} = \pi_j P_{ji}
\end{align}
for all pairs of states $i,j \in S$.
\vspace{3mm}

To verify the detailed-balance condition one may use the following criterion.

\begin{theorem}[Kolmogorov's criterion]
An irreducible, positive recurrent, aperiodic Markov chain with the transition matrix $P$ satisfies the detailed balance if and only if it satisfies
$$P_{j_1 j_2} P_{j_2 j_3} \cdots P_{j_{n-1} j_n} P_{j_n j_1} = P_{j_1 j_n} P_{j_n j_{n-1}} \cdots P_{j_3 j_2} P_{j_2 j_1}$$
for all finite sequences of states
$j_1, j_2, \ldots, j_n \in S.$
\end{theorem}

\begin{theorem}
The evolutionary game model with heterogeneous players presented in Section~\ref{sec:model} satisfies the detailed balance condition iff $a_{+1}+d_{+1}=a_{-1}+d_{-1}$ or if only players of a single type are present.
\end{theorem}

\begin{proof}
Let us consider a pair of neighbors of different types to construct a $4$-step trajectory that violates the Kolmogorov's criterion. Assume that the index of the type $-1$ player is $0$ and that the index of their type $-1$ neighbor is $1$. 
We will denote the states by $(0,s_0; 1,s_1)$ for simplicity. Assume all the other neighbors of the relevant players choose strategy $-1$ and consider the states
\begin{align*}
        s^1&=(0;-1; 1,-1),\\s^2&=(0,+1; 1,-1),\\s^3&=(0,+1; 1,+1),\\ s^4&=(0,-1; 1,+1).
\end{align*}
We have the transitions:
\begin{align*}
    s^1\to s^2\to s^3 \to s^4\to s^1\\
     s^1\to s^4\to s^3 \to s^2\to s^1,
\end{align*}
happening with probabilities
\begin{equation}
\begin{split}
P_{s^1s^2}P_{s^2s^3}P_{s^3s^4}P_{s^4s^1}
&= \frac{1}{1+e^{-4\beta a_{+1}}}\,
   \frac{1}{1+e^{\beta(-3a_{-1}+d_{-1})}} \\
&\times
   \frac{1}{1+e^{\beta(3a_{+1}-d_{+1})}}\,
   \frac{1}{1+e^{4\beta a_{-1}}}\frac{1}{N^4}.
\end{split}
\end{equation}
and
\begin{equation}
\begin{split}
P_{s^1s^4}P_{s^4s^3}P_{s^3s^2}P_{s^2s^1}
&=\frac1{1+e^{-4\beta a_{-1}}}
\frac1{1+e^{\beta (-3a_{+1}+d_{+1})}} \\
&\times
\frac1{1+e^{\beta (3a_{-1}-d_{-1})}}
\frac1{1+e^{4\beta a_{+1}}}\frac1{N^4}.
\end{split}
\end{equation}
If the system satisfied detailed balance, by the Kolmogorov's criterion we would have

\begin{align}
1&=\frac{P_{s^1s^4}P_{s^4s^3}P_{s^3s^2}P_{s^2s^1}}
     {P_{s^1s^2}P_{s^2s^3}P_{s^3s^4}P_{s^4s^1}}\notag\\
&= \exp\!\big[\beta\big(a_{-1}+d_{-1} - a_{+1}-d_{+1}\big)\big].
\end{align}

Hence if $a_{+1}+d_{+1} \neq a_{-1}+d_{-1}$, then the detailed balance does not hold.

Now, if $a_{+1}+d_{+1} = a_{-1}+d_{-1}$, then our model is the Random-Field Ising Model. To see this we set $J=\frac{a_{+1}+d_{+1}}4$, $h_{+1}=d_{+1}-a_{+1}$, $h_{-1}=d_{-1}-a_{-1}$ 

If all players are of the same type, then our model is a standard Ising model hence the detailed balance holds.
\end{proof}

\section{Degree-based mean-field approximation}
\label{app:mf}
We present here both the standard mean-field and the degree-based mean-field approximation \cite{porter,companion} of our stochastic process. 

Let $x, y$ denote the frequencies at which players of types $+1, -1$ choose strategy $+1$ and let $z=x+y$. In standard mean-field approximation we have, 
\begin{align}
\frac{dx}{dt}=(1-p&-x)\frac{e^{\beta 4z a_{+1}}}{e^{\beta 4z a_{+1}}+e^{\beta 4(1-z) d_{+1}}} \notag\\ &- x \frac{e^{\beta 4(1-z) d_{+1}}}{e^{\beta 4(1-z) d_{+1}} +e^{\beta 4z a_{+1}}}\\
\frac{dy}{dt}=(p-&y)\frac{e^{\beta 4z a_{-1}}}{e^{\beta 4z a_{-1}}+e^{\beta 4(1-z)d_{-1}}} \notag\\ &- y \frac{e^{\beta 4(1-z) d_{-1}}}{e^{\beta 4(1-z)d_{-1}} + e^{\beta 4z a_{-1}}}.
\end{align} 

The stationary state is given, for $a_{t_i}=d_{t_i}=t_i$, by
\begin{align}
(1-p-x) &= x e^{\beta 4(1-2z)}\\
(p-y) &= y e^{\beta 4(2z-1)},
\end{align} 
or after simplification
\begin{align}
x = \frac{1-p}{1 + e^{4\beta(1-2z)}}\\
y = \frac{p}{1 + e^{4\beta (2z-1)}}.
\end{align} 
This solution yields a pitchfork bifurcation at $1/\beta_c=2(1-2p)$ for $p<\frac12$, suggesting two phases, like in the Ising model in the mean-field approximation. This is obtained by considering 
\begin{align}
    z=x+y=\frac{1-p}{1 + e^{4\beta(1-2z)}}+\frac{p}{1 + e^{4\beta (2z-1)}}=F(z, \beta).
\end{align}
The point $z=\frac12$ is always a solution of $0=F(z, \beta)=G(z, \beta)-z$. Upon differentiating, we obtain 
\begin{align}
    F_z(z, \beta)=\frac{8\beta(1-2p)e^{4\beta(2z-1)}}{(1+e^{4\beta(2z-1)})^2}-1,
\end{align}
which, for $z=\frac12$, equals $0$ at $1/\beta=1/\beta_c=2(1-2p)$. Furthermore, we have
\begin{align}
    F_{zz}(\frac12, \beta_c)&=0,\\
    F_{zzz}(\frac12, \beta_c)&<0,\\
    F_{\beta, z}(\frac12, \beta_c)&\not=0,
\end{align}
proving that $(\frac12, \beta_c)$ is a supercritical pitchfork bifurcation.
Note that the solution obtained here for $p=0$ is equal to the mean-field solution in the Ising model.

In the degree-based mean-field approximation we take into account the distribution of strategies of neighbors. This leads to the following equations,
\begin{align}
\frac{dx}{dt}=(1-p-x)& \sum_{i=0}^{4}f_{z}(i)\frac{e^{\beta ia_{+1}}}{e^{\beta ia_{+1}}+e^{\beta (4-i)d_{+1}}}\label{nmf1}\\- x & \sum_{i=0}^{4}f_{z}(i)\frac{e^{\beta (4-i)d_{+1}}}{e^{\beta (4-i)d_{+1}}+e^{\beta ia_{+1}}}\nonumber
\end{align}
\begin{align}
\frac{dy}{dt}=(p-y)&\sum_{i=0}^{4}f_{z}(i)\frac{e^{\beta ia_{-1}}}{e^{\beta ia_{-1}}+e^{\beta (4-i)d_{-1}}}\label{nmf2}\\ - y &\sum_{i=0}^{4}f_{z}(i)\frac{e^{\beta (4-i)d_{-1}}}{e^{\beta (4-i)d_{-1}}+e^{\beta ia_{-1}}}.\nonumber
\end{align} 
where $f_{z}(i) = \binom{4}{i} z^{i}(1-z)^{4-i}$ is the probability that a player has $i$ neighbors with strategy $+1$ and $4-i$ with strategy~$-1$. Stationary states are approximated numerically. 

\section{Rare contours}
\label{app:low_p}
It is not clear what condition must a contour satisfy to isolate a region from the global phase. Intuitively, there should be few wide gaps, as these are functionally out-of-phase connection points. 

If a region is enclosed by a complete minority site contour, it effectively has alternating boundary conditions and the communication with the outside is completely cut off. If there are gaps of length one, the minority sites have the same state, and the inside and outside also share the same state, the majority sites in the gaps oscillate uniformly, again yielding low communication. For longer gaps, the majority sites on the contour have large interaction interfaces with the ordered phases and only interact with the minority sites on the boundary, meaning they should convey state better, favoring coordination of inside and outside regions. This can be thought of as an energy-entropy balance. The majority sites act to establish order between the inside and the outside, increasing total reward of majority sites, while minority sites act against it, weakening the connection and introducing disorder. 
As a result, the system requires lower temperatures to establish order and, if there are too many obstacles, the order is lost completely regardless of temperature.

To justify that for low $p$ the problematic contours are rare, we consider an even stronger condition, calling a contour bad if it contains at least fraction $r$ of minority sites. If $r$ is small, there must be many wide gaps, making correlation with the outside likely.

We show that, for a fixed $r$, the probability that $0$ is enclosed in a bad contour is arbitrarily low. The number of contours of length $l$ enclosing $0$ is bounded by $l3^l$. For each such contour, let $X$ be the number of its minority sites. The probability that $X\geq rl$ is
\begin{align*}
\mathbb P(X \geq rl) &= \inf_{t>0}\mathbb P(e^{tX} \geq e^{trl}) \leq \inf_{t>0} \mathbb E(e^{tX})e^{-trl}\\
&\leq \inf_{t>0} (1-p+pe^t)^le^{-trl}= ((\frac{p}{r})^{r}(\frac{1-p}{1-r})^{1-r})^l\\
&\leq p^{rl}C(r)^l,
\end{align*}
where $C(r)$ is a value only dependent on $r$. The intermediate steps use the Markov inequality for $e^{tX}$, the formula for the moment generating function of a binomial variable $\mathbb Ee^{tx}=(1-p+pe^t)^l$ and the inequality $1-p\leq1$.

Using the union bound, the probability of $0$ being enclosed by a bad contour is
$$\mathbb P(0 \text{ enclosed}) \leq \sum_{l=1}^{\infty}l(3p^{r}C(r))^l= c(p),$$
with $\lim_{p\to 0}c(p)=0$. Hence, $0$ is not enclosed in bad regions with high probability.

\end{document}